\documentclass[aps,pre,reprint,superscriptaddress,floatfix]{revtex4-2}
\usepackage{amsmath,mathtools,amssymb,bm,graphicx,booktabs,array,mathrsfs}
\renewcommand{\Im}{\operatorname{Im}}
\renewcommand{\Re}{\operatorname{Re}}
\usepackage[dvipsnames,svgnames]{xcolor} 
\definecolor{citeNeon}{HTML}{E6007E}
\definecolor{linkCoral}{HTML}{FF4D2E}
\definecolor{urlAqua}{HTML}{00B8D9}
\usepackage[colorlinks=true,citecolor=citeNeon,linkcolor=linkCoral,urlcolor=urlAqua]{hyperref}

\begin{document}
	\title{A theory of intermittency in active nematics at a low density of defects}
	\author{Bikram Pal}
	\affiliation{Department of Physical Sciences, Indian Institute of Science Education and Research Kolkata, Mohanpur, 741246, India}
	\affiliation{Max Planck Institute for Dynamics and Self-Organization, Am Fa\ss berg 17, 37077 G\"ottingen, Germany}
	\email{bikram25052005@gmail.com}

	\date{\today}
	
	\begin{abstract}
		In the Stokes limit, we determine vorticity around an isolated defect in active nematic flows. 
		In the dilute-defect regime, where defects are well separated,
		we derive the first- and second-difference equal-time velocity structure functions and 
		obtain their scaling exponents. Our results reveal intermittent bi-fractal scaling in both 
		first- and second-difference structure functions. Direct numerical simulations provide 
		numerical evidence for the analytical predictions over the investigated range of parameters.
	\end{abstract}
	
	\maketitle

	\section{Introduction}
	
	Fluctuations in turbulent flows are not evenly spread in space and time--rare 
	and intense events are hallmarks of these flows. Kolmogorov's 1941 theory 
	assumed self-similarity and predicted the scaling of the $p$-th order 
	equal-time structure function as $S_p(r)=\langle|\delta u_r|^p\rangle\sim r^{\zeta_p}$ 
	with $\zeta_p=p/3$~\cite{Kolmogorov1941}. However, experimental measurements showed 
	$\zeta_p$ to be nonlinear in $p$~\cite{Anselmet1984,Frisch1995,Sreenivasan1997}. 
	There were several attempts to account for this, starting with Kolmogorov's own 
	refinement of the 1941 theory~\cite{Kolmogorov1962}, which produced a rich set 
	of statistical models for further 
	investigation~\cite{Benzi1984,Parisi1985,SheLeveque1994}. 
	Despite these developments, it has remained 
	much harder to derive the exponents from the equations of 
	motion themselves~\cite{Lohse1993,Frisch1995}.
	
	Turbulence-like flows have also been observed in active systems 
	where inertia is negligible. Such \emph{active turbulence} has 
	been observed in bacterial suspensions~\cite{Dombrowski2004,Wensink2012,Dunkel2013}, 
	sperm suspensions~\cite{Creppy2015}, microtubule--kinesin films~\cite{Sanchez2012}, 
	cell monolayers~\cite{Lin2021} and synthetic colloids~\cite{Nishiguchi2015,Mecke2023} 
	(refer to Refs.~\cite{Alert2022,Doostmohammadi2018} for reviews). 
	The statistical properties of these \textit{turbulent states} depend strongly on 
	the class of systems. 
	
	In flocking-type polar models, it has been shown that the 
	energy spectrum can exhibit non-universal scaling~\cite{Bratanov2015}, whereas 
	active nematics exhibit a universal scaling law~\cite{Giomi2015,Alert2020,MartinezPrat2021}. 
	An equally compelling direction of research has remained to study topological defects. 
	The self-propelled $+1/2$ and non-motile $-1/2$ defects play important roles 
	in active nematics~\cite{Giomi2014,Giomi2015}. In the past, they have motivated 
	a particle-like description of active turbulence~\cite{Thampi2013,Thampi2014,Shankar2019}.
	
	In this work, we ask whether these flows are intermittent. Recent experiments on 
	bacterial suspensions have reported both simple~\cite{Wensink2012} and 
	multiscaling~\cite{Liu2012} results. In continuum models like Toner-Tu-Swift--Hohenburg (TTSH), it has 
	been found that the velocity increments are strongly non-Gaussian at large 
	activity~\cite{Mukherjee2023,Backofen2024}. Both Eulerian and Lagrangian 
	structure functions show multiscaling~\cite{Kiran2025}. In this work, we ask this 
	question in active nematics~\cite{Giomi2015,Urzay2017}. 
	In the Stokes limit, energy transfer across scales has produced mixed 
	results~\cite{Alert2020,Carenza2020,Pearce2026}. 
	However, it is known that there is no conventional energy cascade, which 
	is a usual property of inertial turbulence~\cite{Linkmann2020,Linkmann2019}. 
	Therefore, it is nontrivial for 
	such systems to show intermittency and anomalous scaling of velocity structure
	functions. Recently, it has been shown that intermittency 
	in active nematics remains hidden due to analytic contributions from the smooth  
	flow and only arises when second-difference structure functions are 
	considered~\cite{Pal2026}. However, an analytical approach to obtaining such exponents 
	remains unexplored.
	
	In this work, we address this question in the dilute-defect regime, 
	where the flow contains very few defects. Under certain approximations, 
	we determine the flow around an isolated 
	defect~\cite{Giomi2013,Pismen2013,Shankar2018,Cortese2018} 
	and thereby show that, 
	in the dilute-defect density limit, active nematic flows show multiscaling 
	(bi-fractal) even in the first-difference structure function~\cite{Frisch1978}. 
	We use state-of-the-art 
	direct numerical simulations (DNSs) to test our
	analytical predictions, finding good agreement over the
	investigated range of parameters.
	
	The paper is organized as follows. Section~II introduces the model, 
	and Sec.~III identifies the dimensionless parameters. Next, in Sec.~IV, we obtain 
	the vorticity near an isolated defect and then we discuss a few remarks about the obtained 
	solution in Sec.~V. In Sec.~VI, we introduce intermittency, how it is measured, 
	and then we compute the first- and second-difference structure functions in 
	Secs.~VII and VIII. Furthermore, we obtain vorticity-gradient statistics in Sec.~IX and 
	finally present our discussion in Sec.~X.

	\section{Model}
	
	We use the Beris Edwards formulation~\cite{BerisEdwards1994} of active 
	nematohydrodynamics~\cite{SimhaRamaswamy2002,marenduzzo,ThampiYeomans2016,
		Doostmohammadi2018,Alert2020,ThampiSubstrateFriction2014}, 
	where the dynamics of nematic order is coupled to the incompressible Navier--Stokes equation 
	through nematic and active contributions to the stress. The orientational order is described 
	by the symmetric trace-zero tensor, $Q_{ij} = q_0\left(n_i n_j - \delta_{ij}/2\right)$.
	Here, $n_i$ is the director, $q_0$ measures the strength of the nematic order and 
	$\delta_{ij}$ is the Kronecker delta. The thermodynamics of the nematic is governed by 
	the Landau--de Gennes free energy $\mathcal{F} = \int d^2r [ \frac{K}{2}\left(\partial_k Q_{ij}\right)^2
	+ \frac{A}{2}\,Q_{ij}Q_{ji} 
	+ \frac{C}{4}\left(Q_{ij}Q_{ji}\right)^2 ]$~~\cite{deGennesProst1993}. 
	Here, $K$ is elastic constant and 
	$A,C$ are constant coefficients. The molecular field $\mathcal{H}_{ij}$ that drives 
	$Q_{ij}$ towards a minimum of $\mathcal{F}$ is $\mathcal{H}_{ij} = 
	-{\delta \mathcal{F}}/{\delta Q_{ij}}+ \delta_{ij}\,\mathrm{Tr}(\,
	{\delta \mathcal{F}}/{\delta Q_{kl}})/2$.
	The order parameter and the velocity field $u_i$ then obey
	\begin{align}
		(\partial_t + u_k\partial_k)\,Q_{ij} - \mathcal{S}_{ij} &= \Gamma\,\mathcal{H}_{ij}, \label{eq:QijEq}\\
		\rho_0\,(\partial_t + u_k\partial_k)\,u_i &= \partial_j \Pi_{ij}, \label{eq:NSEq}
	\end{align}
	together with the incompressibility condition $\partial_k u_k = 0$. Here $\rho_0$ 
	is the fluid density, $\Gamma$ the rotational diffusivity. Furthermore, 
	$\mathcal{S}_{ij} = (\xi E_{ik} + \Omega_{ik})(Q_{kj} + \frac{1}{2}\delta_{kj})
	+ (Q_{ik} + \frac{1}{2}\delta_{ik})(\xi E_{kj} - \Omega_{kj})
	- 2\xi \left(Q_{ij} + \frac{1}{2}\delta_{ij}\right) Q_{kl}\,\partial_k u_l$,
	and describes how velocity gradients rotate and align the nematic.
	Here, $E_{ij}=(\partial_j u_i+\partial_i u_j)/2$ 
	and $\Omega_{ij}=(\partial_j u_i-\partial_i u_j)/2$ 
	are the strain-rate and vorticity tensors 
	and $\xi$ is the flow-alignment parameter that determines whether the nematic 
	aligns with the flow or tumbles in it.  The total stress tensor is $\Pi_{ij}$ 
	and is a sum of three parts, $\Pi_{ij} = \Pi_{ij}^{\rm hydro} +\Pi_{ij}^{\rm active}+ 
	\Pi_{ij}^{\rm passive} $ where, $\Pi_{ij}^{\rm hydro} =-P\delta_{ij} + 2\eta E_{ij},$
	$\Pi_{ij}^{\rm active} =-\alpha\, Q_{ij},$ and 
	$\Pi_{ij}^{\rm passive} =2\xi (Q_{ij} + \frac{1}{2}\delta_{ij}) Q_{kl}\mathcal{H}_{lk}
	- \xi\,\mathcal{H}_{ik}(Q_{kj} + \frac{1}{2}\delta_{kj})
	- \xi (Q_{ik} + \frac{1}{2}\delta_{ik})\mathcal{H}_{kj}
	- \partial_i Q_{kl}\,{\delta \mathcal{F}}/{\delta(\partial_j Q_{lk})}
	+ Q_{ik}\mathcal{H}_{kj} - \mathcal{H}_{ik}Q_{kj}$.
	Here the first contribution is the usual viscous stress with pressure $P$ and viscosity $\eta$,
	the second contribution is active stress that is linear in the order parameter and whose strength is
	determined by activity $\alpha$~\cite{Ramaswamy2010,Marchetti2013}. The third contribution
	describes the elastic stresses generated by distortions of the nematic.
	A positive $\alpha$ corresponds to an extensile nematic~\cite{Hatwalne2004}.
	We provide our results for $\alpha>0$.
	
	We work in two dimensions in the Stokes limit where we only balance the forces. 
	This limit describes active nematics at low Reynolds number. We also set $\xi=0$ which leaves
	the nematic orientation coupled to the local fluid rotation but not to the 
	strain induced alignment of the flow. In 2D, $Q_{ij}$ is a symmetric, 
	trace-free $2\times2$ matrix and has only two independent components, $Q_{xx}$ and $Q_{xy}$.
	We combine the two components into one complex order parameter~\cite{ChaikinLubensky1995},
	\begin{equation}
		q = Q_{xx} + i Q_{xy} = Se^{i\Phi},
	\end{equation}
	where $S=q_0/2$ is the magnitude of $q$ and its phase is related to the 
	director angle $\theta$ by $\theta=\Phi/2$. As a result, 
	a winding number $m=\pm 1$ of $\Phi$ correspond to $\pm 1/2$ defect.
	
	In new complex order parameter, eq.~\eqref{eq:QijEq} reduces to 
	\begin{equation}
		D_tq=i\omega q+\Gamma H
		\label{eq:Dtq}
	\end{equation}
	where $D_t=\partial_t+u_k\partial_k$, $\omega=\partial_xu_y-\partial_yu_x$ 
	denotes vorticity and $H=K\nabla^2q+(|A|-2C|q|^2)q$ is the molecular field 
	$\mathcal{H}_{ij}$ in new variable $q$. One can write $q=Se^{i\Phi}$ and 
	divide eq.~\eqref{eq:Dtq} by $q$ to obtain,
	\begin{align}
		\Im(q^*H)&=\frac{S^2}{\Gamma}(D_t\Phi-\omega)\label{eq:ImqH},\\
		\Re(q^*H)&=\frac{S}{\Gamma}D_tS.\label{eq:ReqH}
	\end{align}
	Here $q^*$ denotes complex conjugate of $q$. 
	We define the phase relaxation rate $h\equiv D_t\Phi-\omega$. 
	Now using expression of $H$, we find
	$\Im(q^*H)=K\nabla\!\cdot(S^2\nabla\Phi)$ that yields,
	$h=\Gamma K\left[\nabla^2\Phi+2\,\nabla\ln S\cdot\nabla\Phi\right]$. 
	The real part $\Re(q^*H)$ decides the evolution of scalar nematic order
	parameter $S$. In direct numerical simulations, away from defect cores, 
	it is observed that the amplitude varies weakly in space and evolves 
	slowly in time. Fig.~\ref{fig:1}(a) (inset) shows normalised $S$ field
	which clearly shows that $S$ is homogeneous and isotropic at scales larges 
	than the defect cores. We therefore neglect its dynamics  
	$D_tS\simeq 0$ and spatial variation $\nabla S=0$. This makes our system 
	appreciably simple and  
	$h$ reduces to
	\begin{equation}
		h=\Gamma K\nabla^2\Phi .
		\label{eq:h}
	\end{equation}
	Similarly, we reduce eq.~\eqref{eq:NSEq} to obtain,
	\begin{equation}
		\omega=\frac{\alpha}{\eta}\Im\left\{\mathscr{B}(q)\right\}+\kappa\left[h+\nabla^{-2}\{h,\Phi\}\right],
		\label{eq:omegaeq}
	\end{equation}
	where $\mathscr{B}=(\partial_x-i\partial_y)^2\nabla^{-2}=\partial_z\partial_{z^*}^{-1}$
	is an operator~\cite{Ahlfors1966,Stein1970}, 
	$\{f,g\}=\partial_xf\partial_yg-\partial_yf\partial_xg$ is the Poisson 
	bracket and $\kappa={2S^2}/{\Gamma\eta}$ is a dimensionless constant. Hence, we have 
	reduced the problem to the evolution of $\omega$ and $\Phi$,
	\begin{align}
		\begin{cases}
			D_t\Phi=\omega+h,\\
			\omega=\frac{\alpha}{\eta}\Im\left\{\mathscr{B}(q)\right\}+\kappa\left[h+\nabla^{-2}\{h,\Phi\}\right].
		\end{cases}
		\label{eq:game}
	\end{align}

	\section{Dimensionless parameters}
	\label{sec:scal}
	
	As we argued from phenomenological evidence that $S$ remains constant outside defect
	core radius, its value is determined by free energy minima i.e., $S^2_0=|A|/2C$
	Therefore, we define $\tilde{q}=q/S_0$ such that $|\tilde{q}|=1$ in the 
	ordered state. Then we can write,
	$H=|A|S_0(\ell_N^2\nabla^2\tilde{q}+(1-|\tilde{q}|^2)\tilde{q})$.
	Here, $\ell_N=\sqrt{K/|A|}$ denotes the nematic core length which is
	the characteristic distance over which the elastic energy cost $K|\nabla q|^2$ 
	balances bulk contribution $|A||q|^2$. This defines 
	the radius of the defect cores~\cite{Hemingway2016}.
	
\begin{figure*}[t]
		\centering
		\includegraphics[width=\linewidth]{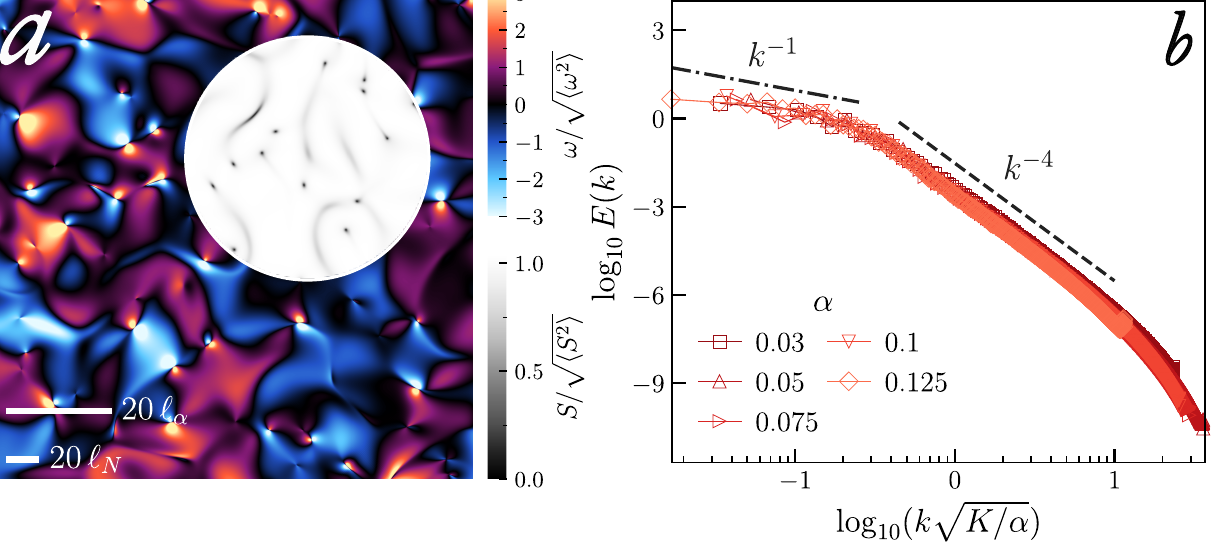}
		\caption{
			(a) Pseudo-color plot of the vorticity $\omega$, normalised by its
			rms value, in the non-equilibrium stationary state at
			activity $\alpha=0.03$. The circular inset shows the
			normalised scalar order parameter $S/\sqrt{\langle S^2\rangle}$ in
			grey scale. The two scale bars mark $20\,\ell_\alpha$ and
			$20\,\ell_N$, showing the separation between the active length
			$\ell_\alpha$ and the nematic core length $\ell_N$. 
			(b) Kinetic-energy spectra $E(k)$ (shifted vertically for clarity) 
			for different activity parameters $\alpha$
			(see legend), plotted against dimensionless wavenumber $k\sqrt{K/\alpha}$. 
			The dash-dotted and dashed lines
			show the $k^{-1}$ and $k^{-4}$ power laws respectively. Resultant scaling is in agreement
			with predictions made in Ref.~\cite{Alert2020,MartinezPrat2021}.
		}
		\label{fig:1}
	\end{figure*}

	On the other hand, the active stress $\alpha Q$ competes with
	elastic stress $K\nabla^2 Q$ which sets the active length 
	$\ell_\alpha=\sqrt{K/\alpha}$. Using these length scales, 
	we define dimensionless activity number,
	\begin{equation}
		\mathscr{N}=\frac{\ell^2_N}{\ell_\alpha^2}=\frac{\alpha}{|A|}
	\end{equation}
	that measures activity relative to the bulk ordering strength or in 
	other words, the separation of scale between these two length scales.
	When $\mathscr{N}\ll1$, cores are much smaller than active length 
	and vice-versa. Figure~\ref{fig:1}(a) shows
	a comparison of these two length scales in the pseudo-color plot of the
	normalised vorticity field plot. This work focuses on the limit 
	$\mathscr{N}\ll1$ which provides a considerable separation of scales between
	these two length scales.

	Furthermore, from eq.~\eqref{eq:omegaeq} we can write 
	$\eta\omega\sim \alpha|\mathscr{B}(q)|\sim \alpha S_0$ (as 
	$\|\mathscr Bq\|_{L^2}=\|q\|_{L^2}$). This gives us a natural vorticity 
	$\omega_0=\alpha S_0\eta^{-1}$ which we set to 
	$\omega_0=2\sigma_a$ and we call $\sigma_a$ active strain rate. 
	Therefore, we define the active time scale to be $t_\alpha=\sigma_a^{-1}$.
	With these quantities, now we non-dimensionalize eq.\eqref{eq:game}.

	Let $\rho$ denote the distance from a defect core. We scale the order 
	parameter, distance and time with $q=S_0\tilde q$, $\rho=\ell_\alpha\tilde\rho$,
	$t=t_\alpha\tilde t$ and define
	$\tilde\nabla=\ell_\alpha\nabla$, $\tilde D_t=t_\alpha D_t$ and 
	$\tilde\omega=\omega/\sigma_a$.
	The evolution equation for $\tilde q$ reduces to,
	\begin{equation}
		\tilde D_t\tilde q=i\tilde\omega\,\tilde q+\beta\tilde H,
	\end{equation}
	where
	$\tilde H=\tilde\nabla^2\tilde q+\mathscr 
	N^{-1}(1-|\tilde q|^2)\tilde q$ and 
	$\beta={4S_0}/{\kappa}$
	is a dimensionless number. 
	Similarly, one can obtain the vorticity evolution
	by dividing $\sigma_a$ in \eqref{eq:omegaeq}.
	Finally, we arrive at
	\begin{align}
		\begin{cases}
				\tilde{D_t}\Phi=\tilde\omega+\tilde h,\\
				\tilde\omega=2\Im\{\mathscr B(\tilde q)\}
				+\kappa[\tilde h+\tilde\nabla^{-2}\{\tilde h,\Phi\}].
		\end{cases}
	\end{align}
	Here $\mathscr B$ is scale invariant, $\Phi$ is dimensionless, 
	$\tilde h={h}/{\sigma_a}=\beta\,\tilde\nabla^2\Phi$ and the bracket
	$\tilde\nabla^{-2}\{\cdot,\cdot\}$ is taken with respect to the rescaled coordinates.

	\section{Solution for an isolated defect}
	
	From now on we use scaled units i.e., lengths in $\ell_\alpha$, 
	time in $t_\alpha$, $q$ in $S_0$ and we drop all tildes. 
	The equations become
	\begin{align}
		\begin{cases}
			D_t\Phi=\omega+h,\\
			\omega=2\Im\{\mathscr{B}e^{i\Phi}\}+\kappa\left[h+\nabla^{-2}\{h,\Phi\}\right],
			\label{eq:EOM}
		\end{cases}
	\end{align}
	with $h=\beta\nabla^2\Phi$ and $\kappa=4S_0/\beta$. Our goal is 
	to build vorticity near one isolated topological defect.
	
	An isolated defect has an angular structure fixed by its topological charge that 
	gives a leading order behavior,
	\begin{equation}
		\Phi(\rho,\varphi)=\Phi^{(0)}=m\varphi+\phi_\pm
	\end{equation}
	for $m=\pm1$ where $m=+1$ and $m=-1$ correspond to $+1/2$ and $-1/2$ 
	defects, respectively. The validity of this approximation, including 
	the effects of corrections to the leading-order phase field, is discussed later.

	An isolated defect has a unique centre and therefore we describe the 
	vorticity field in polar coordinates $(\rho,\varphi)$, where $\rho$ is 
	distance from the defect core and $\varphi$ is azimuthal angle. We decompose 
	vorticity field into angular Fourier modes,
	\begin{equation}
		\omega(\rho,\varphi)=\sum_{n=-\infty}^{\infty}\omega_n(\rho)e^{in\varphi},
	\end{equation}
	where $n\in\mathbb Z$ is angular Fourier index and $\omega_n(\rho)$ is 
	radial amplitude of the mode. We seek scale-invariant solutions for 
	which the radial amplitude of each mode exhibits a power-law dependence 
	on the distance from the defect core~\cite{Moffatt1964}. Thus, for an individual Fourier mode,
	\begin{equation}
		\omega^{(n)}(\rho,\varphi)=A_n\rho^\lambda e^{in\varphi}.
	\end{equation}
	Here, $A_n$ is a constant amplitude and $\lambda$ is the radial scaling 
	exponent to be determined from the governing equations. 
	
	In the steady defect frame, we have,
	\begin{equation}
		D_t\Phi\simeq \bm{u}\cdot\nabla\Phi^{(0)}
		=m\rho^{-1}u_\varphi,
	\end{equation}
	where we have used $\nabla\Phi^{(0)}=(m/\rho)\bm{e}_\varphi$.
	To relate the vorticity to the velocity, we introduce the streamfunction 
	$\psi$ defined such that $u_\rho=\rho^{-1}\partial_\varphi\psi$,
	$u_\varphi=-\partial_\rho\psi$, and $\omega=-\nabla^2\psi$.
	For the $n$-th Fourier mode, we seek a streamfunction of the form
	$\psi^{(n)}(\rho,\varphi)=\Psi_n\rho^{\lambda+2}e^{in\varphi},$
	where $\Psi_n$ is a constant amplitude. Using the polar-coordinate 
	Laplacian,
	\begin{equation}
		\nabla^2\left(\rho^{\lambda+2}e^{in\varphi}\right)=\left[(\lambda+2)^2-n^2\right]\rho^\lambda e^{in\varphi}.
		\label{eq:laplacian}
	\end{equation}
	Now recall, $\omega^{(n)}=A_n\rho^\lambda e^{in\varphi}$
	and $\omega=-\nabla^2\psi$ which yields
	\begin{equation}
		\Psi_n=-\frac{A_n}{(\lambda+2)^2-n^2}.
	\end{equation}
	
	The corresponding azimuthal velocity is therefore
	$u_\varphi^{(n)}=-(\lambda+2)\Psi_n\rho^{\lambda+1}e^{in\varphi}$.
	Now, we substitute this expression into advective derivative, then
	the contribution of the $n$-th Fourier mode to $D_t\Phi$ becomes
	\begin{align}
		(D_t\Phi)_n=M_n(\lambda)\omega^{(n)},
		\label{eq:phi_mode}
	\end{align}
	where $M_n(\lambda)={m(\lambda+2)}/((\lambda+2)^2-n^2).$

	Furthermore, from eq.~\eqref{eq:phi_mode} and eq.~\eqref{eq:EOM}, 
	we can write $h_n=\left[M_n(\lambda)-1\right]A_n$ and 
	consequently, the corresponding mode is 
	$h^{(n)}(\rho,\varphi)=h_n\rho^\lambda e^{in\varphi}$.
	
	Now we compute the Poisson bracket in polar coordinates,
	$\{f,g\}=\rho^{-1}\left(\partial_\rho f\,\partial_\varphi 
	g-\partial_\varphi f\,\partial_\rho g\right)$.
	For $f=h^{(n)}$ and $g=\Phi^{(0)}$,
	\begin{align}
		\{h^{(n)},\Phi^{(0)}\}
		=\frac{m}{\rho}\partial_\rho h^{(n)}
		=m\lambda h_n\rho^{\lambda-2}e^{in\varphi}.
	\end{align}
	Using eq.~\eqref{eq:laplacian}, we apply the 
	inverse Laplacian mode by mode to obtain,
	\begin{equation}
		\nabla^{-2}\{h,\Phi^{(0)}\}\big|_n
		=b_n(\lambda)h_n\rho^\lambda e^{in\varphi},
		\label{eq:en}
	\end{equation}
	where $b_n(\lambda)={m\lambda}/(\lambda^2-n^2)$.
	
	Now, to obtain the $n$-th Fourier mode of 
	$\Im\left\{\mathscr{B}e^{i\Phi}\right\}$ we evaluate
	\begin{equation}
		F(\rho,\varphi)=2\Im\{\mathscr{B}e^{i\Phi^{(0)}}\}.
	\end{equation}
	We first evaluate the action of $\mathscr{B}$ on
	$e^{im\varphi}$. In polar coordinates, the differential
	operator can be written as
	\begin{equation}
		D\equiv\partial_x-i\partial_y
		=e^{-i\varphi}\left(
		\partial_\rho-i\rho^{-1}\partial_\varphi
		\right),
	\end{equation}
	such that $\mathscr{B}=D^2\nabla^{-2}$.
	Using the polar-coordinate Laplacian,
	$\nabla^2\left(\rho^\lambda e^{im\varphi}\right)
	=(\lambda^2-m^2)\rho^{\lambda-2}e^{im\varphi}$.
	We use this and choose $\lambda=2$,
	\begin{equation}
		\nabla^{-2}e^{im\varphi}=\frac{\rho^2}{4-m^2}e^{im\varphi}.
	\end{equation}
	Then we apply $D$ twice to obtain
	\begin{equation}
		\mathscr{B}e^{im\varphi}=\frac{m}{2-m}e^{i(m-2)\varphi}.
		\label{eq:B_action}
	\end{equation}
	Therefore, we can write,
	\begin{equation}
		\mathscr{B}e^{i\Phi^{(0)}}=\frac{m}{2-m}e^{i\phi_\pm}e^{i(m-2)\varphi}.
	\end{equation}
	Hence, we obtain, $F_+(\varphi)=-2\sin(\varphi-\phi_+)$ and 
	$F_-(\varphi)=(2/3)\sin(3\varphi-\phi_-)$. Now, one can write the 
	$n$-th Fourier mode of $F$ as
	\begin{align}
		F_n^{(+)}&=i e^{-i\phi_+}\delta_{n,1}-i e^{i\phi_+}\delta_{n,-1},\\
		F_n^{(-)}&=-\frac{i}{3}e^{-i\phi_-}\delta_{n,3}+\frac{i}{3}e^{i\phi_-}\delta_{n,-3}.
	\end{align}
	
	Finally, for a given defect charge
	$m=\pm1$, the equation for the $n$-th Fourier mode reads
	\begin{equation}
		L_n(\lambda)A_n=F_n,
		\label{eq:Ln}
	\end{equation}
	where,
	\begin{equation}
		L_n(\lambda)=1+\kappa[1+b_n(\lambda)][1-M_n(\lambda)].
		\label{eq:L}
	\end{equation}

	We wish to solve Eq.~\eqref{eq:Ln}. We first consider the 
	corresponding homogeneous equation, $L_n(\lambda)=0$. 
	Let \(\lambda_{n,j}\) denote the roots for a given angular 
	mode \(n\). The homogeneous solution in that mode is then
	\begin{equation}
		\omega_n^{\mathrm h}(\rho)
		=\sum_j C_{n,j}\rho^{\lambda_{n,j}}.
		\label{eq:homogeneous_solution}
	\end{equation}
	Here, the amplitudes $C_{n,j}$ are determined by matching the flow
	at the defect core radius or at far-field region.

	Next, we obtain the particular solution (for only those modes where 
	active driving is present for that kind of defect) by setting $\lambda=0$,
	since the active drive is independent of $\rho$. This gives
	\begin{equation}
		\omega_n^{\mathrm p}(\rho)
		=\frac{F_n}{L_n(0)}.
		\label{eq:particular_solution}
	\end{equation}
	
	Note that eq.~\eqref{eq:Ln} is diagonal in Fourier modes and 
	hence different angular modes are independent. The active forcing 
	has nonzero Fourier components only in the set $\mathcal F_{+1}=\{-1,1\}$ 
	for a $+1/2$ defect and $\mathcal F_{-1}=\{-3,3\}$ for a $-1/2$ defect. 
	Since the forcing is independent of $\rho$, the particular solution is 
	obtained by setting $\lambda=0$, which gives the leading-order, 
	radially independent vorticity response in these sectors. Within the 
	forced sectors, the homogeneous solutions with $\lambda\neq0$ describe 
	radial corrections to this leading-order response.
	
	In the following, we adopt an asymptotic truncation in which we 
	retain the homogeneous corrections only in the Fourier sectors 
	with a nonzero leading-order forced response. We neglect homogeneous 
	solutions in the remaining sectors, which would constitute independent 
	radial contributions rather than corrections to the leading-order forced 
	solution. Accordingly, we set
	
	\begin{equation}
		C_{n,j}=0,\forall n\notin \mathcal{F}_m.
	\end{equation}
	
	Therefore, within this approximation, the full solution
	including particular solution and its radial corrections is
	\begin{equation}
		\omega_n(\rho)=
		\begin{cases}
			\displaystyle
			\frac{F_n}{L_n(0)}
			+\sum_j C_{n,j}\rho^{\lambda_{n,j}},
			& n\in\mathcal F_m,\\
			0,
			& n\notin\mathcal F_m,
		\end{cases}
		\label{eq:general_mode_solution}
	\end{equation}
	where $\mathcal F_{+1}=\{-1,1\}$ and
	$\mathcal F_{-1}=\{-3,3\}$.
	The real-space vorticity (for a given defect) 
	now can be reconstructed 
	taking a sum over the forced Fourier modes,
	\begin{equation}
		\omega(\rho,\varphi)
		=\sum_{n\in\mathcal F_m}\left(\frac{F_n}{L_n(0)}+\sum_j C_{n,j}\rho^{\lambda_{n,j}}\right)e^{in\varphi}.
		\label{eq:full_vorticity}
	\end{equation}
	Moreover, since vorticity is real, the Fourier amplitudes must also satisfy
	$C_{-n,j}=C_{n,j}^*,$ and $\lambda_{-n,j}=\lambda_{n,j}$.
	
	Now we compute the coefficients of the particular solution.
	From eq.~\eqref{eq:L}, we have
	\begin{equation}
		L_n(0)
		=1+\kappa\left(1-\frac{2m}{4-n^2}\right).
	\end{equation}
	Let $A_n^{\rm p}=F_n/L_n(0)$ then,
	\begin{align}
		A_{\pm 1}^{\rm p}&=\pm i e^{\mp i\phi_+}/(1+\kappa/3)\\
		A_{\pm 3}^{\rm p}&=\mp i e^{\mp i\phi_-}/(3+9\kappa/5).
	\end{align}
	corresponding to $\pm 1/2$ defects respectively.
	The particular solution is 
	\begin{align}
		\omega_+^{\mathrm p}(\varphi)&=\frac{-2}{1+\kappa/3}
		\sin(\varphi-\phi_+)\\
		\omega_-^{\mathrm p}(\varphi)&=\frac{2}{3+9\kappa/5}
		\sin(3\varphi-\phi_-).
		\label{eq:particular}
	\end{align}
	for the two types of defects respectively.
	
	Next, we will analyze the homogeneous part of the solution. Before that,
	we recall that we are considering the low-$\alpha$ regime, where the
	number of defects in the flow is very small. Consequently, the
	characteristic separation between defects, $\ell_d$, is large.
	We can therefore construct a Voronoi tessellation of the flow based
	on the positions of the defect cores~\cite{Okabe2000}. Each cell has a characteristic
	radius $\ell_d$, and within each cell, the flow is primarily dictated
	by the defect core located inside it.
	
	The homogeneous part has two unknowns $C_{n,j}$ and $\lambda_{n,j}$.
	The latter is obtained by finding root of the $L_n(\lambda)$. Notice 
	that the roots depend on the defect charge, the Fourier mode, and 
	$\kappa$. To compare our results with direct numerical simulations, 
	we use $\kappa\simeq 30$, which is close to the value used in our 
	simulations (refer to table~\ref{tab:characteristic_exponents}). Details
	of direct numerical simulations are available in the Supplemental Material.
	
	\begin{table}[ht]
		\centering
		\renewcommand{\arraystretch}{1.15}
		\setlength{\tabcolsep}{14pt}
		\begin{tabular}{rr}
			\toprule
			\toprule
			$(m,n)=(+1,\pm1)$ & $(m,n)=(-1,\pm3)$ \\
			\midrule
			$-2.633945$ & $-5.526363$ \\
			$-1.602063$ & $-2.554113$ \\
			$-0.397937$ & $\phantom{-}0.554113$ \\
			$\phantom{-}0.633945$ & $\phantom{-}3.526363$ \\
			\bottomrule
			\bottomrule
		\end{tabular}
		\caption{Characteristic exponents $\lambda$ of the homogeneous solutions
			for the forced Fourier modes of the $\pm1/2$ defects at $\kappa=30$.}
		\label{tab:characteristic_exponents}
	\end{table}

	We now separate the homogeneous solution into contributions
	from negative and positive characteristic exponents. The
	$\lambda<0$ case corresponds to modes that decay away from
	the defect core, whereas $\lambda>0$ case corresponds
	to modes that grow towards the boundary of the Voronoi cell.
	Therefore, we rewrite the homogeneous solution as
	\begin{align}
		\omega_n^{\mathrm h}(\rho)
		={}&
		\sum_{\lambda_{n,j}<0}
		\widetilde C_{n,j}^-
		\left(\frac{\ell_N}{\rho}\right)^{|\lambda_{n,j}|}
		+
		\sum_{\lambda_{n,j}>0}
		\widetilde C_{n,j}^+
		\left(\frac{\rho}{\ell_d}\right)^{\lambda_{n,j}}.
		\label{eq:homogeneous_split}
	\end{align}
	Here, $\ell_N$ is the nematic core length and $\ell_d$
	is the characteristic distance between defects. The
	coefficients $\widetilde C_{n,j}^-$ are determined by
	matching the flow to the defect-core solution at
	$\rho\sim\ell_N$, while $\widetilde C_{n,j}^+$ are
	determined by matching to the surrounding flow at
	$\rho\sim\ell_d$.
	Since the flow is continuous across these matching
	regions, the rescaled coefficients are dimensionless
	amplitudes. Assuming that the matching does not introduce
	any additional large or small parameter, we expect
	$\widetilde C_{n,j}^\pm=\mathcal O(1)$.

	We wish to build a solution in the range
	$\ell_N\ll\rho\ll\ell_d$. 
	For negative exponents, the mode with the
	smallest $|\lambda_{n,j}|$ decays most slowly away from the defect
	core. Similarly, among the positive exponents, the mode with the
	smallest $\lambda_{n,j}$ grows most slowly towards the boundary of
	the Voronoi cell. Therefore, these modes provide leading
	homogeneous corrections. Hence,
	\begin{align}
		\omega_n^{\mathrm h}(\rho)
		\simeq{}&
		\widetilde C_n^-
		\left(\frac{\ell_N}{\rho}\right)^{|\lambda_n^-|}
		+
		\widetilde C_n^+
		\left(\frac{\rho}{\ell_d}\right)^{\lambda_n^+},
		\label{eq:homogeneous_dominant}
	\end{align}
	where $\lambda_n^-$ and $\lambda_n^+$ denote, the
	negative and positive characteristic exponents closest to zero,
	respectively. 
	
	However, we intend our solution to describe the intermediate
	range $\ell_N\ll\rho\ll\ell_d$, where the homogeneous
	corrections are dominated by the $|\lambda|$ closest to zero contributions.
	The more singular negative-exponent mode around the $-1/2$
	defect, $\widetilde C_3^-(\ell_N/\rho)^{2.554}$, decays
	rapidly away from the core. We neglect this contribution
	in the following, assuming that its matching amplitude is
	sufficiently small for it to remain subdominant over the
	radial range relevant to our analysis. The remaining
	neglected modes are similarly sub-leading, being suppressed
	by additional powers of $\ell_N/\rho$ or $\rho/\ell_d$.
	For the $+1/2$ defect, we similarly retain the negative 
	exponent mode with $\lambda\simeq-0.398$, which gives the
	leading singular correction near the core. We neglect
	the other homogeneous contributions within the
	intermediate-range approximation.
	Using Table~\ref{tab:characteristic_exponents} at
	$\kappa=30$, the vorticity profiles around the two defects
	are therefore
	\begin{align}
		\omega_+
		\simeq{}&
		\frac{-2 \,\sin(\varphi-\phi_+)}{1+\kappa/3}
		+2\Re\left\{
		e^{i\varphi}\widetilde C_1^-
		\left(\frac{\ell_N}{\rho}\right)^{\gamma}
		\right\},\nonumber\\
		\omega_-
		\simeq{}&
		\frac{2\,\sin(3\varphi-\phi_-)}{3+9\kappa/5}
		+2\Re\left\{
		e^{3i\varphi}\widetilde C_3^+
		\left(\frac{\rho}{\ell_d}\right)^{\delta}
		\right\}.
		\label{eq:vorticity}
	\end{align}
	Here $\gamma\simeq0.397937$ and $\delta\simeq0.554113$.
	The solution is an asymptotic approximation in $\ell_N\ll\rho\ll\ell_d$ .

	\begin{figure*}[t]
		\centering
		\includegraphics[width=\linewidth]{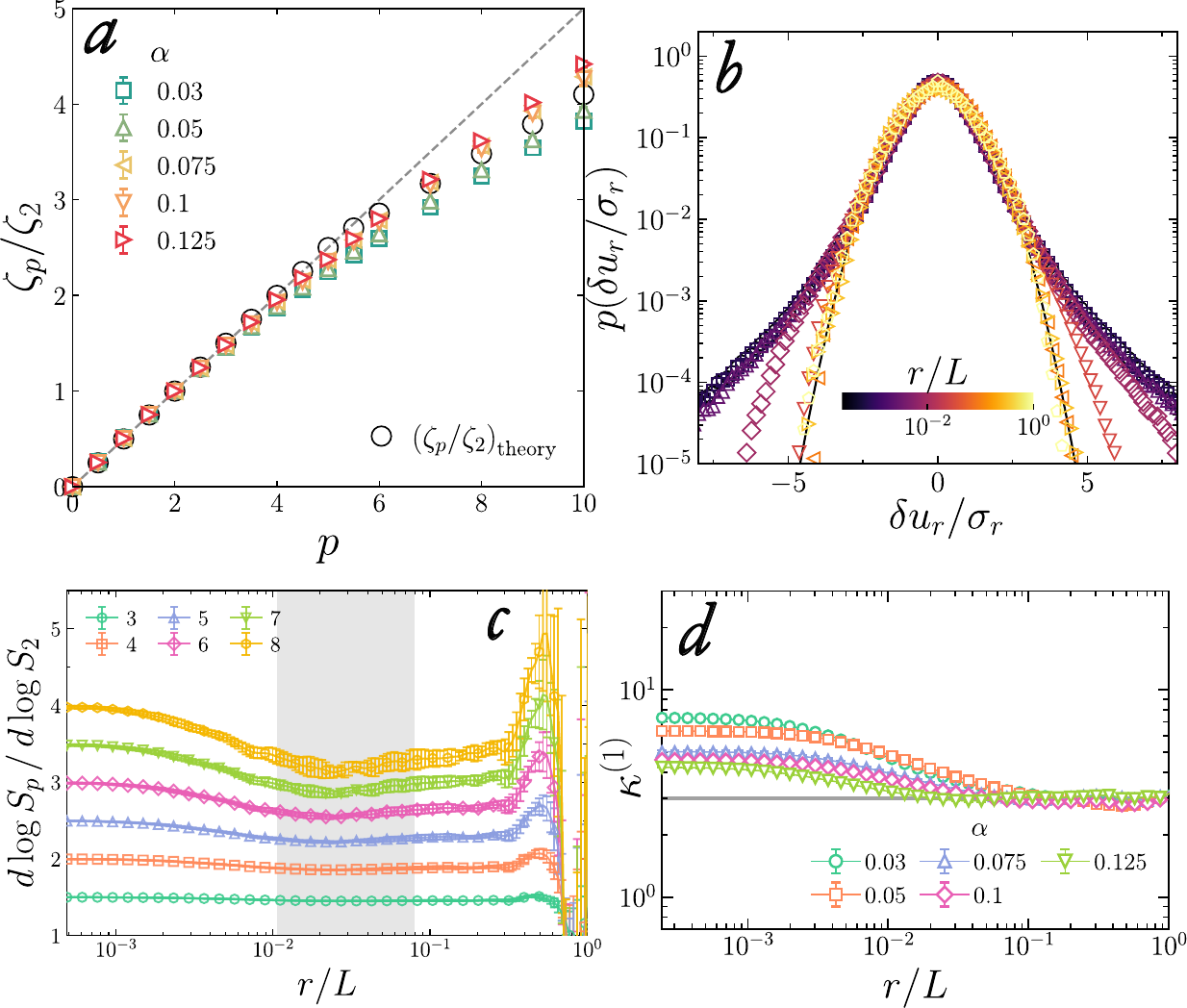}
		\caption{
			Statistics of the first-difference velocity increment $\delta u_r$ for
			different activity parameters $\alpha$ (see legends).
			(a) Scaling exponents $\zeta_p/\zeta_2$ obtained using ESS, are plotted
			against $p$. The dashed line shows the monofractal
			(linear) scaling prediction $\zeta_p/\zeta_2=p/2$ and the open black circles
			show the theoretical prediction from Sec.~VII. 
			(b) Probability distribution functions of $\delta u_r$ normalised by
			its standard deviation $\sigma_r$, for dimensionless separations $r/L$ 
			(see color bar).
			(c) Local slopes $d\log S_p/d\log S_2$ as functions of $r/L$ for
			$p=3,\dots,8$ (see legend). The grey band marks the range of $r$ over
			which the ESS exponents in (a) are extracted. Error-bars were obtained 
			from standard deviation of 10 different snapshots.
			(d) Kurtosis $\kappa^{(1)}$ of $\delta u_r$ versus $r/L$. The
			horizontal grey line marks the Gaussian value.
		}
		\label{fig:2}
	\end{figure*}

	\section{Remarks on the solution}
	
	Till now, we have used the pure defect phase $\Phi^{(0)}=m\varphi+\phi_\pm$
	and therefore, eq.~\eqref{eq:h} would give $h=0$.
	However, from the phase equation, $h=D_t\Phi-\omega$ from the flow. Hence the
	particular solution satisfies,
	\begin{equation}
		h_n=\big[M_n(0)-1\big]\omega_n^{\rm p}.
	\end{equation}
	This vanishes only if $n^2=4-2m$, which has no integer
	solution. Hence $h_n\neq0$ and $\Phi^{(0)}$ alone cannot solve the equations.
	
	Therefore, we write $\Phi=\Phi^{(0)}+\Phi^{(1)}$, with
	\begin{equation}
		\beta\nabla^2\Phi^{(1)}=h .
		\label{eq:poisson}
	\end{equation}
	Then, a term $h_n\rho^{\lambda}e^{in\varphi}$ gives
	\begin{equation}
		\Phi^{(1)}_n=\frac{h_n\rho^{\lambda+2}e^{in\varphi}}{\beta[(\lambda+2)^2-n^2]}.
	\end{equation}
	Therefore, in the leading order contributions (corresponding to $\lambda=0$), 
	$\Phi^{(1)}$ grows as $\rho^2$. Since, the pure-defect description holds only 
	while $|\Phi^{(1)}|\ll1$, we obtain a new length scale $\rho^*_\pm$ corresponding  
	to $\pm1/2$ defects such that for $\rho\ll\rho^*_\pm$, the pure defect phase produce
	consistent results. Formally, the asymptotically approximated solution is therefore 
	valid for
	\begin{equation}
		\ell_N\ll\rho\ll\min\{\rho^*_\pm,\ell_d\}.
		\label{eq:valid}
	\end{equation}
	
	Despite these approximations, the solution is able to capture essential physics.
	Notice that the leading behavior of the solution has amplitudes
	$2/(1+\kappa/3)$ and $2/(3+9\kappa/5)$ for the
	$+1/2$ and $-1/2$ defects, respectively. Thus, the
	vorticity response is considerably stronger for
	the $+1/2$ defect. Furthermore, the leading homogeneous
	correction near the defect core has a markedly different
	radial dependence for the two charges. For the $+1/2$ defect,
	it decays as $(\ell_N/\rho)^{\gamma}$, whereas for the
	$-1/2$ defect the corresponding contribution grows as
	$(\rho/\ell_d)^{\delta}$. The latter is therefore
	negligible near the core. This asymmetry implies that the 
	flow is predominantly influenced by the $+1/2$ defects, 
	while the contribution from the $-1/2$ defects is strongly 
	suppressed away from their cores.
	This is consistent with our numerical observations, where
	the intense vorticity structures are predominantly
	associated with $+1/2$ defects. This can be seen from fig.~\ref{fig:1}(a)
	where patches of oppositely signed lobes (corresponding to $+1/2$ defects) 
	are much more prominent than any other 3-fold geometry structure that one would have 
	expected for a $-1/2$ defect (refer to~\cite{video} for a movie of the flow).
	
	Next, we use the obtained solution and probe intermittency in 
	the flow.

	\section{Intermittency}
	
	We will now use the isolated-defect solution to investigate the origin 
	of intermittency in the flow. Intermittency is commonly characterized 
	by the scaling of velocity structure functions, which measure the moments 
	of velocity increments across a separation $r$. Let $\mathbf r$ be a 
	separation vector of magnitude $r$, measured in units of $\ell_\alpha$, 
	and let $\hat{\mathbf r}=\mathbf r/r$. We define the first- and second-order 
	velocity increments as
	\begin{align}
		\delta u_r &=
		[\mathbf u(\mathbf x+\mathbf r)-\mathbf u(\mathbf x)]
		\cdot\hat{\mathbf r},\\
		\delta^2 u_r &=
		[\mathbf u(\mathbf x+\mathbf r)+\mathbf u(\mathbf x-\mathbf r)
		-2\mathbf u(\mathbf x)]\cdot\hat{\mathbf r}.
	\end{align}
	The corresponding scaling ans\"atze for the structure functions are
	\begin{align}
		S_p(r)&=\langle|\delta u_r|^p\rangle
		\sim r^{\zeta_p},\\
		\Sigma_p(r)&=\langle|\delta^2u_r|^p\rangle
		\sim r^{\zeta_p^\Sigma}.
	\end{align}
	Here, the averages are taken over spatial positions $\mathbf x$ and
	orientations of $\mathbf r$. For a smooth velocity field, the first- 
	and second-order increments scale as $\delta u_r\sim r$ and 
	$\delta^2u_r\sim r^2$, respectively. As a result, the structure-function 
	exponents are $\zeta_p=p$ and $\zeta_p^\Sigma=2p$. 
	Deviations from these linear relations indicate a departure from
	smooth and uniform scaling. Rare events with unusually large velocity 
	increments can contribute disproportionately to high-order moments which 
	leads to nonlinear dependence of the scaling exponents on $p$. This 
	departure from linear scaling is the signature of intermittency.
	
	To calculate the structure functions, we use the isolated-defect 
	solution developed above and construct a \textit{dilute-defect} 
	description of the flow. We assume a separation of scales, 
	$\ell_N\ll\ell_d$. Let $n_d\sim\ell_d^{-2}$ denote the density of defects. 
	Since the total topological charge vanishes, the densities of the two 
	defect species are equal $n_+=n_-=n_d/2$. We assign each point in the 
	domain to its nearest defect, thereby partitioning the domain into 
	Voronoi cells (as mentioned before). Each cell has a characteristic 
	area of order $n_d^{-1}$ and is approximated by a disc of radius of 
	order $\ell_d$. Within this approximation, the flow in each cell is 
	described by the solution associated with the defect at its center.
	
	The isolated-defect solution is valid only up to the radial scale 
	$R_s=\min\{\rho_s^*,\ell_d\}$, where $s=\pm$ labels the defect charge 
	and $\rho_s^*$ is the corresponding limit of validity of the pure-defect 
	approximation. Therefore we integrate in space only upto $R_s$. Let 
	$\delta^{(k)}u_r$ denote either the first- or second-order increment 
	($k=1,2$). The $p$-th moment can then be written as a sum over the defect cells,
	\begin{equation}
		\left\langle|\delta^{(k)}u_r|^p\right\rangle
		=\frac{1}{\mathcal A}
		\sum_{\text{defects}}\int_{\text{cell}}
		|\delta^{(k)}u_r|^p
		=\frac{n_d}{2}\sum_{s=\pm}\mathscr{I}_{k,p}^s(r),
		\label{eq:Favg}
	\end{equation}
	where $\mathcal A$ is the total area of the domain. Here, 
	$\mathscr I^s_{k,p}(r)$ denotes the contribution from a single 
	defect of charge $s/2$, given as
	\begin{equation}
		\mathscr I^s_{k,p}(r)
		=2\pi\int_0^{R_s}\rho\,d\rho\,
		\left\langle|\delta^{(k)}u_r|^p
		\right\rangle_{\varphi,\hat{\mathbf r}}.
		\label{eq:Is}
	\end{equation}
	The average $\langle\cdot\rangle_{\varphi,\hat{\mathbf r}}$ is taken 
	over the polar angle $\varphi$ of the position relative to the defect 
	and the orientation of the separation vector. Using this formulation,
	we will now be able to calculate $S_p(r)$ and $\Sigma_p(r)$.
	
	\begin{figure*}[t]
		\centering
		\includegraphics[width=\linewidth]{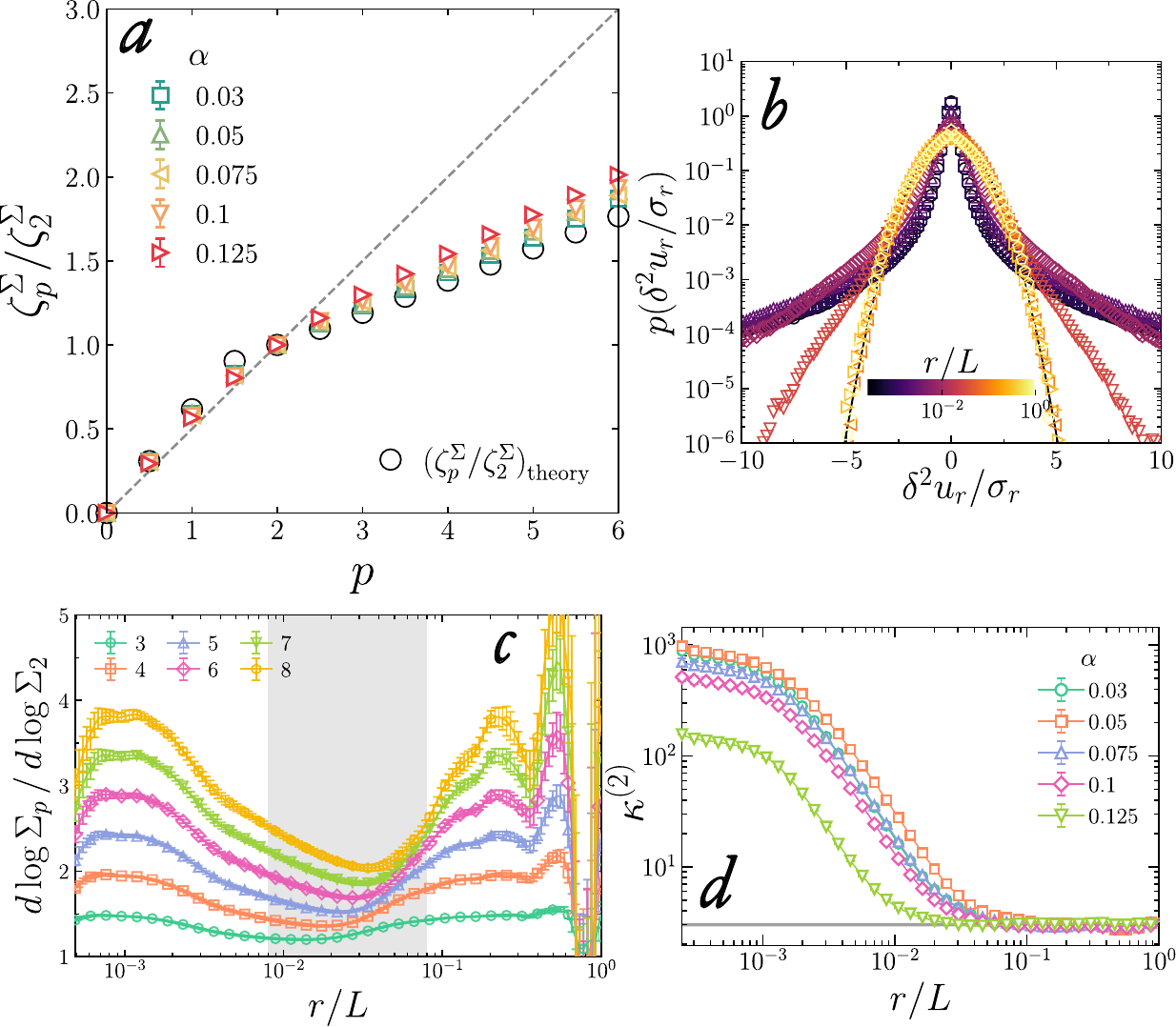}
		\caption{
			Statistics of the second-difference velocity increment $\delta^2 u_r$ for
			different activity parameters $\alpha$ (see legends).
			(a) Scaling exponents $\zeta^\Sigma_p/\zeta^\Sigma_2$ obtained using ESS, are plotted
			against $p$. The dashed line shows the monofractal
			(linear) scaling prediction $p/2$ and the open black circles
			show the theoretical prediction from Sec.~VIII. 
			(b) Probability distribution functions of $\delta^2 u_r$ normalised by
			its standard deviation $\sigma_r$, for dimensionless separations $r/L$ 
			(see color bar).
			(c) Local slopes $d\log \Sigma_p/d\log \Sigma_2$ as functions of $r/L$ for
			$p=3,\dots,8$ (see legend). The grey band marks the range of $r$ over
			which the ESS exponents in (a) are extracted. Error-bars were obtained 
			from standard deviation of 10 different snapshots.
			(d) Kurtosis $\kappa^{(2)}$ of $\delta^2 u_r$ versus $r/L$. The
			horizontal grey line marks the Gaussian value.
		}
		\label{fig:3}
	\end{figure*}

	\section{First-difference structure function}
	
	We write the velocity as $\bm u=\bm u_{(0)}+\bm u_{(1)}$, where the two parts come
	from the leading order term and correction terms of vorticity in
	Eq.~\eqref{eq:vorticity}. For convenience we define,
	$A_+=2/(1+\kappa/3)$, $A_-=2/(3+9\kappa/5)$,
	$a_+=2|\widetilde C_1^-|$ and $a_-=2|\widetilde C_3^+|$. Then,
	\begin{align}
		\omega_+&\sim A_+\rho^0+a_+\Big(\frac{\ell_N}{\rho}\Big)^{\gamma},\nonumber\\
		\omega_-&\sim A_-\rho^0+a_-\Big(\frac{\rho}{\ell_d}\Big)^{\delta}.
	\end{align}
	Recall that a vorticity mode of the form $\omega(\rho,\varphi)\sim \rho^\lambda e^{in\varphi}$
	generates a velocity field scaling as $u(\rho)\sim \rho^{\lambda+1}$.
	Hence,
	\begin{align}
		u^\pm_{(0)}&\sim A_\pm\rho,\nonumber\\
		u^+_{(1)}&\sim a_+\ell_N^{\gamma}\rho^{1-\gamma},\nonumber\\
		u^-_{(1)}&\sim a_-\ell_d^{-\delta}\rho^{1+\delta}.
		\label{eq:velocity_scaling}
	\end{align}
	Next, we proceed to calculate $\delta u_r$.
	Take $u\sim B\rho^{\mu}$ and a separation $r$ with $\ell_N\ll r\ll R_s$.
	Now there are two possibilities. 
	
	First, when $\rho\ll r$, the sampling points
	(used to calculate $\delta u_r$) lie much closer to the defect than the 
	separation distance. Consequently, the 
	velocity difference is dominated by the velocity field at a distance 
	of order $r$ from the defect i.e., $\delta u_r\sim u(r)-u(\rho)\sim Br^\mu$.

	Second, when $\rho\gg r$, the velocity field varies weakly over this 
	separation and is locally smooth, hence we can do a Taylor expansion about $\mathbf x$
	which yields,
	$\delta u_r\simeq r\,\hat{\mathbf r}\cdot\nabla u(\mathbf x)$.
	Therefore, we have
	$\delta u_r\sim Br\rho^{\mu-1}$.
	
	Combining both cases,
	\begin{equation}
		\delta u_r\sim
		\begin{cases}
			B\,r^{\mu}, & \rho\ll r,\\
			B\,r\,\rho^{\mu-1}, & \rho\gg r.
		\end{cases}
	\end{equation}
	Therefore, we break each contributions into two parts
	\begin{equation}
		\mathscr I^s_{1,p}(r)\sim B^p\Big[r^{\mu p}\int_0^r\rho\,d\rho
		+r^p\int_r^{R_s}\rho^{1+(\mu-1)p}d\rho\Big].
		\label{eq:rule}
	\end{equation}
	Ideally, the lower integration limit should be of order $\ell_N$, as the 
	asymptotic defect solution is not valid inside the core. However, we set 
	it to zero for convenience since $r\gg\ell_N$, this does not affect the 
	leading-order scaling results.

	For both defect, the leading velocity contribution scales
	as $u_{(0)}^\pm\sim A_\pm\rho$. Set
	$B=A_\pm$ and $\mu=1$ in Eq.~\eqref{eq:rule},
	to obtain
	\begin{align}
		\mathscr I_{1,p}^{\pm}(r)\big|_{(0)}
		&\sim A_\pm^pr^p
		\int_0^{R_\pm}\rho\,d\rho
		\sim A_\pm^p R_\pm^2r^p.
		\label{eq:I_leading}
	\end{align}
	
	From Eq.~\eqref{eq:velocity_scaling}, the leading homogeneous
	correction around a $+1/2$ defect scales as $u_{(1)}^+\sim a_+\ell_N^\gamma\rho^{1-\gamma}$.
	Set, $B=a_+\ell_N^\gamma$ and
	$\mu=1-\gamma$ and we will now evaluate the near- and far-region
	contributions separately.
	
	For $\ell_N\ll\rho\ll r$, the velocity increment scales as
	$\delta u_r\sim a_+\ell_N^\gamma r^{1-\gamma}$. Therefore,
	\begin{align}
		\mathscr I_{1,p}^{+,\mathrm{near}}(r)\big|_{(1)}
		&\sim a_+^p\ell_N^{\gamma p}
		r^{(1-\gamma)p}\int_0^r\rho\,d\rho\nonumber\\
		&\sim a_+^p\ell_N^{\gamma p}
		r^{(1-\gamma)p+2}.
		\label{eq:I_plus_near}
	\end{align}
	
	For $\rho\gg r$, the increment is determined by the
	local velocity gradient, $\delta u_r\sim r|\nabla u_{(1)}^+|\sim a_+\ell_N^\gamma r\rho^{-\gamma}.$
	Hence,
	\begin{align}
		\mathscr I_{1,p}^{+,\mathrm{far}}(r)\big|_{(1)}
		&\sim a_+^p\ell_N^{\gamma p}r^p
		\int_r^{R_+}\rho^{1-\gamma p}\,d\rho\nonumber\\
		&\sim a_+^p\ell_N^{\gamma p}r^p
		\frac{R_+^{2-\gamma p}-r^{2-\gamma p}}
		{2-\gamma p},
		\label{eq:I_plus_far}
	\end{align}
	for $\gamma p\neq2$.
	Evidently, the asymptotic behavior depends on the value of $\gamma p$.
	Combining both contributions from near and far regions,
	we obtain
	\begin{equation}
		\mathscr I_{1,p}^{+}(r)\big|_{(1)}
		\sim a_+^p\ell_N^{\gamma p}
		\begin{cases}
			R_+^{2-\gamma p}r^p,
			&\gamma p<2,\\[2mm]
			r^{(1-\gamma)p+2},
			&\gamma p>2.
		\end{cases}
		\label{eq:I_plus_correction}
	\end{equation}
	At the marginal value $\gamma p=2$, the far-region
	integral gives log contributions.
	
	Similarly, one can calculate the contribution from 
	leading homogeneous correction for $-1/2$ defects. 
	Upon calculation, one obtains
	\begin{equation}
		\mathscr I_{1,p}^{-}(r)\big|_{(1)}
		\sim a_-^p R_-^2
		\left(\frac{R_-}{\ell_d}\right)^{\delta p}r^p.
		\label{eq:I_minus_correction}
	\end{equation}
	Notice that the homogeneous correction around a $-1/2$ defect
	only re-normalizes the pre-factor of the smooth contribution
	and does not generate a new scaling exponent as $\delta>0$.
	
	Using Eqs.~\eqref{eq:I_leading},
	\eqref{eq:I_plus_correction}, and
	\eqref{eq:I_minus_correction}, we obtain, 
	\begin{equation}
		S_p(r)\sim n_d\left[
		\mathcal K_p r^p+
		a_+^p\ell_N^{\gamma p}\Theta_p(r)
		\right],
		\label{eq:Sp_first}
	\end{equation}
	where $\mathcal K_p$ is an $r$-independent pre-factor
	containing all regular contributions and
	\begin{equation}
		\Theta_p(r)=
		\begin{cases}
			R_+^{2-\gamma p}r^p,&\gamma p<2,\\
			r^{(1-\gamma)p+2},&\gamma p>2.
		\end{cases}
	\end{equation}
	
	For $\gamma p<2$, all contributions scale as $r^p$.
	For $\gamma p>2$, the two competing powers are
	$r^p$ and $r^{(1-\gamma)p+2}$. In the limit of
	sufficiently small $r$, the smaller exponent dominates.
	As a result, we obtain a bi-fractal scaling law
	\begin{equation}
		\zeta_p=\min\left\{p,(1-\gamma)p+2\right\},
		\label{eq:zeta1}
	\end{equation}
	with a crossover at $p_c=2/\gamma\simeq5.026$~\cite{Frisch1978,BecKhanin2007}. 
	Thus we 
	obtain intermittency which is entirely from the singular 
	homogeneous correction around $+1/2$ defects. 
	Since $\zeta_2=2$, the predictions of the exponents obtained 
	through extended self similarity (ESS) method~\cite{Benzi1993PRE,Benzi1993EPL} 
	is given as 
	\begin{equation}
		\frac{\zeta_p}{\zeta_2}=
		\begin{cases}
			\displaystyle\frac{p}{2},&p\leq p_c,\\
			\displaystyle\frac{(1-\gamma)p+2}{2},&p>p_c.
		\end{cases}
	\end{equation}
	
	Figure~\ref{fig:2}(a) shows the first difference exponents obtained using ESS 
	method for different activity parameter (see legend) and it is compared 
	against the theoretical predictions (marked in open black circles).
	The DNS results show good agreement with these predictions over the fitting range.
	Further evidence of intermittency is provided through probability
	distributions of first difference velocity increments for different values 
	of $r$ that shows fat tails at small $r$ (refer to Fig.\ref{fig:2}(b)).  
	Complementary evidence through kurtosis also shows signatures of intermittency
	as $\kappa^{(1)}$ show significant departure from its Gaussian value at small
	$r$ (refer to Fig.\ref{fig:2}(d)).  
	
	\begin{figure*}[t]
		\centering
		\includegraphics[width=\linewidth]{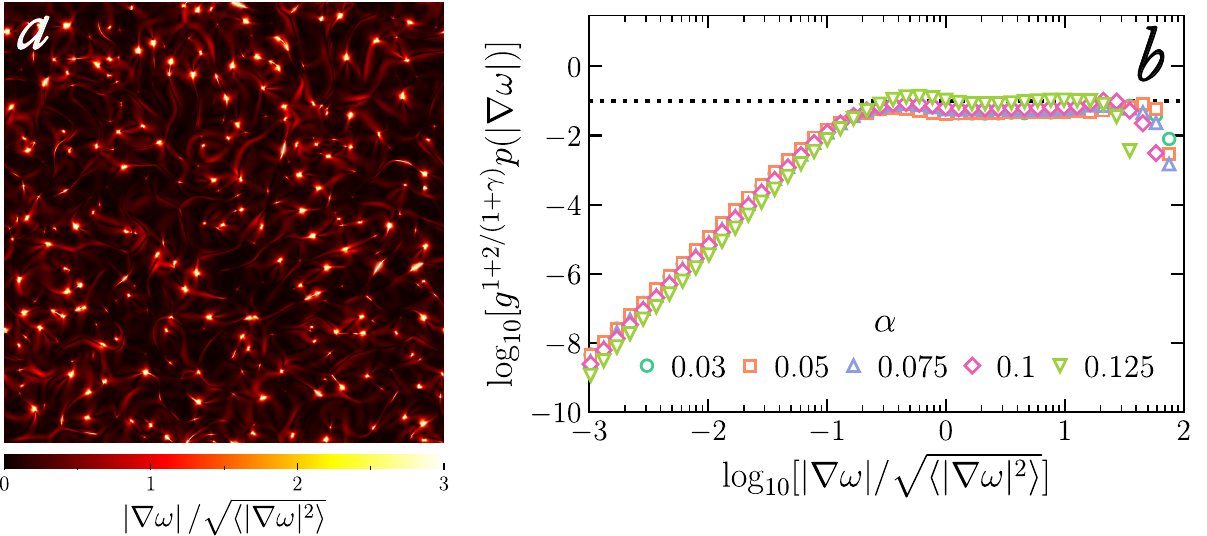}
		\caption{
			Vorticity-gradient statistics.
			(a) Pseudo-color plot of the vorticity-gradient magnitude
			$|\nabla\omega|$, normalised by its rms value (see colour bar), in NESS at $\alpha=0.03$.
			(b) Compensated probability density function 
			$g^{1+2/(1+\gamma)}\,p(g)$ of the normalised vorticity-gradient
			magnitude $g=|\nabla\omega|/\sqrt{\langle|\nabla\omega|^2\rangle}$ for
			different activity parameters $\alpha$ (see legend).
			The dotted line is a guide to the eye for a plateau.
		}
		\label{fig:4}
	\end{figure*}
	
	\section{Second-difference structure function}
	Now we will calculate the $\Sigma_p(r)$ using the
	same velocity decomposition $\mathbf u=\mathbf u_{(0)}+\mathbf u_{(1)}$.
	Similarly, we will have two contributions from near and far regions.
	
	For $\rho\ll r$, 
	$\mathbf x+\mathbf r$ and $\mathbf x-\mathbf r$ are both at
	distances of order $r$ from the defect, whereas $\mathbf x$
	is much closer to it. Hence the $\delta^2 u_r$ is dominated by the
	contributions from the two displaced points which gives $\delta^2u_r\sim Br^\mu$.

	On the other hand, for $\rho\gg r$, the velocity field varies
	smoothly over the separation $r$ and Taylor expansion gives,
	\begin{align}
		\mathbf u(\mathbf x\pm\mathbf r)&=\mathbf u(\mathbf x)
		\pm(\mathbf r\cdot\nabla)\mathbf u(\mathbf x)\nonumber\\
		&+\frac{1}{2}(\mathbf r\cdot\nabla)^2
		\mathbf u(\mathbf x)+\mathcal O(r^3)
	\end{align}
	Therefore, 
	$\delta^2u_r\simeq r^2[(\hat{\mathbf r}\cdot\nabla)^2\mathbf u]\cdot\hat{\mathbf r}.$
	Now, the curvature scales as $|\nabla\nabla\mathbf u|\sim B\rho^{\mu-2}$ and therefore,
	$\delta^2u_r\sim Br^2\rho^{\mu-2}$.
	
	Taking together, we obtain
	\begin{equation}
		\delta^2u_r\sim
		\begin{cases}
			Br^\mu, & \rho\ll r,\\
			Br^2\rho^{\mu-2}, & \rho\gg r.
		\end{cases}
		\label{eq:second_difference_scaling}
	\end{equation}
	Similarly, the contributions from near and far regions 
	can be broken into two parts as before,
	\begin{align}
		\mathscr I_{2,p}(r)
		\sim B^p\Bigg[
		&r^{\mu p}\int_0^r\rho\,d\rho
		+r^{2p}\int_r^R
		\rho^{1+(\mu-2)p}\,d\rho
		\Bigg].
		\label{eq:general_second_integral}
	\end{align}
	Similar algebra gives the leading contribution for both defects,
	\begin{equation}
		\mathscr I_{2,p}^{\pm}(r)\big|_{(0)}
		\sim A_\pm^p
		\begin{cases}
			R_\pm^{2-p}r^{2p}, & p<2,\\
			r^{p+2}, & p>2.
		\end{cases}
		\label{eq:I2_leading}
	\end{equation}
	The leading correction contribution for $+1/2$ defects is given as,
	\begin{equation}
		\mathscr I_{2,p}^{+}(r)\big|_{(1)}
		\sim a_+^p\ell_N^{\gamma p}
		\begin{cases}
			R_+^{2-(1+\gamma)p}r^{2p},
			&(1+\gamma)p<2,\\
			r^{(1-\gamma)p+2},
			&(1+\gamma)p>2.
		\end{cases}
		\label{eq:I2_plus_correction}
	\end{equation}
	On the other hand, leading correction contribution for $-1/2$ 
	defects is
	\begin{equation}
		\mathscr I_{2,p}^{-}(r)\big|_{(1)}
		\sim a_-^p\ell_d^{-\delta p}
		\begin{cases}
			R_-^{2-(1-\delta)p}r^{2p},
			&(1-\delta)p<2,\\
			r^{(1+\delta)p+2},
			&(1-\delta)p>2.
		\end{cases}
		\label{eq:I2_minus_correction}
	\end{equation}
	Adding all contributions from the two defect species,
	and suppressing common numerical and defect-density
	prefactors, we obtain
	\begin{align}
		\Sigma_p(r)\sim{}&
		\sum_{s=\pm} A_s^p
		\begin{cases}
			R_s^{2-p}r^{2p},&p<2,\\
			r^{p+2},&p>2
		\end{cases}
		\nonumber\\
		&+a_+^p\ell_N^{\gamma p}
		\begin{cases}
			R_+^{2-(1+\gamma)p}r^{2p},
			&(1+\gamma)p<2,\\
			r^{(1-\gamma)p+2},
			&(1+\gamma)p>2
		\end{cases}
		\nonumber\\
		&+a_-^p\ell_d^{-\delta p}
		\begin{cases}
			R_-^{2-(1-\delta)p}r^{2p},
			&(1-\delta)p<2,\\
			r^{(1+\delta)p+2},
			&(1-\delta)p>2.
		\end{cases}
		\label{eq:Sigma_p}
	\end{align}
	As a result, the second-difference equal time 
	velocity structure function also exhibits a bi-fractal scaling
	\begin{equation}
		\zeta_p^\Sigma=\min\left\{2p,\,(1-\gamma)p+2\right\},
		\label{eq:zeta_p_second}
	\end{equation}
	with a crossover at $p_c=2/(1+\gamma)\simeq1.431$. Therefore, 
	the second-difference structure functions exhibit stronger
	intermittency, even at lower orders. 
	This intermittency originates from the angular dependence
	of the leading-order vorticity, which has a direction-dependent
	limit as the defect core is approached. Consequently, the
	velocity field exhibits a kink-like behavior near the defect core.
	The singular $+1/2$
	defect mode shifts the crossover from $p_c=2$ to $p_c\simeq1.431$
	and modifies the scaling exponent beyond the crossover.
	
	Figure~\ref{fig:3}(a) shows the second difference exponents (using ESS 
	method) for various activity values (see legend) and it is compared 
	against the theoretical predictions (marked in open black circles).
	The DNS results show good agreement with the asymptotic predictions over the fitting range.
	Along with this, intermittency is also captured through probability
	distributions of second difference velocity increments for different separations 
	which show pronounced fat tails at small $r$ (refer to Fig.\ref{fig:3}(b)).  
	In addition, kurtosis of second difference velocity increment ($\kappa^{(2)}$) also shows 
	clear non-Gaussian behavior with a strong departure from Gaussian value at small
	$r$ (refer to Fig.\ref{fig:3}(d)).
	
	\section{Vorticity-gradient statistics}
	\label{sec:vgrad}

	Next, we will use the isolated-defect solution to obtain the
	probability distribution of the vorticity-gradient $G\equiv|\nabla\omega|$.
	This gives us a measure of extreme events in the flow~\cite{Schumacher2007,Buaria2019}.
	We stick to polar coordinates with center at defect cores and we use,
	\begin{equation}
		G^2=(\partial_\rho\omega)^2+
		\rho^{-2}(\partial_\varphi\omega)^2.
		\label{eq:G_definition}
	\end{equation}
	We re-write the vorticity near two defect as
	\begin{equation}
		\omega_\pm=\mp A_\pm\sin\theta_\pm
		\left[1+t_\pm(\rho)\right],
		\label{eq:omega_gradient}
	\end{equation}
	where $\theta_+=\varphi-\phi_+,$ $\theta_-=3\varphi-\phi_-,$
	and $t_+(\rho)=d^+\rho^{-\gamma},$ $t_-(\rho)=d^-\rho^\delta,$
	with $d^+=A_+a_+\ell_N^\gamma$ and
	$d^-=A_-a_-\ell_d^{-\delta}$. Using this one obtains,
	\begin{equation}
		G_\pm=\frac{A_\pm}{\rho}F_\pm,
		\label{eq:G}
	\end{equation}
	where
	\begin{align}
		F_+^2={}&
		(1+t_+)^2\cos^2\theta_+
		+\gamma^2t_+^2\sin^2\theta_+,
		\label{eq:Fplus}\\
		F_-^2={}&
		9(1+t_-)^2\cos^2\theta_-
		+\delta^2t_-^2\sin^2\theta_-.
		\label{eq:Fminus}
	\end{align}
	We are interested in the tail of the probability
	distribution. As the vorticity gradients become large
	close to the defect cores, this tail is determined by the
	small-$\rho$ behavior of Eq.~\eqref{eq:G}.
	
	For a single defect, let $\mathscr P_\pm(G>g)$ denote the
	fraction of area such that the vorticity-gradient magnitude
	exceeds a threshold $g$ inside it. Approximating the
	defect cell by a disc, we write
	\begin{align}
		\mathscr P_\pm(G>g)
		&\simeq \frac{n_d}{2}
		\int_0^{2\pi}\int_0^{\rho_{g,\pm}(\theta)}
		\rho\,d\rho\,d\theta \nonumber\\
		&= \frac{n_d}{4}
		\int_0^{2\pi}
		\rho_{g,\pm}^2(\theta)\,d\theta,
		\label{eq:PG}
	\end{align}
	where $\rho_{g,\pm}(\theta)$ is such that
	$G_\pm\bigl(\rho_{g,\pm}(\theta),\theta\bigr)=g$.
	Now we will compute contributions from defects.
	
	For positive defects, $t_+$ diverges
	as $\rho\to0$. Thus, sufficiently close to the defect,
	$t_+\gg1$ and Eq.~\eqref{eq:Fplus} reduces to
	$F_+\simeq t_+\sqrt{\cos^2\theta_++\gamma^2\sin^2\theta_+}.$
	Define, $f_\gamma(\theta)=\cos^2\theta+\gamma^2\sin^2\theta$,
	and then from Eq.~\eqref{eq:G}, we obtain
	\begin{equation}
		G_+\simeq
		A_+d^+\rho^{-(1+\gamma)}
		\sqrt{f_\gamma(\theta_+)}.
		\label{eq:Gplus_asymptotic}
	\end{equation}
	Therefore, the threshold radius satisfying
	$G_+(\rho_{g,+},\theta_+)=g$ can be written as
	\begin{equation}
		\rho_{g,+}(\theta_+)
		\simeq
		\left[A_+d^+g^{-1}\sqrt{f_\gamma(\theta_+)}\right]^{\frac{1}{1+\gamma}}.
		\label{eq:rhog_plus}
	\end{equation}
	Substituting Eq.~\eqref{eq:rhog_plus} into
	Eq.~\eqref{eq:PG}, we obtain
	\begin{align}
		\mathscr P_+(G>g)
		\simeq{}&
		\frac{n_d}{4}
		(A_+d^+g^{-1})^{\frac{2}{1+\gamma}}
		\int_0^{2\pi}
		f_\gamma(\theta)^{\frac{1}{1+\gamma}}
		\,d\theta.
	\end{align}
	Finally, we obtain $\mathscr P_+(G>g)\sim
	g^{-\frac{2}{1+\gamma}}$.
	Similar algebraic steps carrier out for
	$-1/2$ defects which yield
	$\mathscr P_-(G>g)\sim g^{-2}$.
	
	Adding the contributions from two defects, 
	\begin{equation}
		\mathscr P(G>g)
		\simeq
		K_+g^{-\frac{2}{1+\gamma}}
		+K_-g^{-2}.
		\label{eq:PG_total}
	\end{equation}
	where $K_\pm$ are constant numbers.
	The probability density function $p(g)$ is obtained 
	taking a derivative of $\mathscr{P}$. Therefore,
	\begin{equation}
		p(g)\simeq\frac{2K_+}{1+\gamma}g^{-\left(1+\frac{2}{1+\gamma}\right)}+2K_-g^{-3}.
		\label{eq:PDF_G}
	\end{equation}
	Since $1+2/(1+\gamma)<3$, the positive-defect
	contribution dominates the large-$g$ tail. As a result,
	\begin{equation}
		p(g)\sim g^{-\left(1+\frac{2}{1+\gamma}\right)}.
		\label{eq:PDF_G_final}
	\end{equation}
	Thus, the singular homogeneous correction produces a large vorticity-gradient
	at $+1/2$ defect cores and therefore it suggests that the extreme events are 
	near $+1/2$ defects.
	
	Figure~\ref{fig:4}(a) shows pseudo-color plot of vorticity gradient magnitude field
	normalised by its rms value (see colorbar). It shows strong
	bright spots centered near the $+1/2$ defect cores which dominate the extreme events of
	the flow. Figure~\ref{fig:4}(b) shows compensated (with the predicted power law) probability 
	distribution of normalised $g$ which clearly shows a plateau for more than a decade for $g$
	for different values of activity parameters. This provides further numerical support for the predicted power-law behaviour of the vorticity-gradient distribution.

	\section{Discussion}
	
	In this work, we first reduce the equation of motion for 
	active nematics in the Stokes limit. Using non-dimensionalisation,
	we obtain two length scales---the active length $\ell_\alpha$ and 
	the defect core radius $\ell_N$---using which we define the dimensionless
	activity $\mathscr{N}$. For $\mathscr{N}\ll 1$, when the defect cores are
	sufficiently small and a very small number of defects are present in the flow,
	such that their separation is large ($\ell_d\gg\ell_N$), we determine the 
	vorticity in the range $\ell_N\ll\rho\ll \ell_d$ for an isolated defect of 
	charge $\pm 1/2$. The solution allows us to consider the flow as a sea of 
	widely separated defects, which allows us to compute the $p$-th order 
	first- and second-difference equal-time velocity structure functions. 
	The calculation predicts that active nematic flows are intermittent even in
	the first differences of the velocity increments when $\mathscr{N}\ll 1$.
	The second-difference structure functions show stronger intermittency, as 
	the departure from the simple linear scaling law appears at lower-order moments.
	The obtained exponents were tested against state-of-the-art DNSs, and the results 
	show good agreement with the predicted scaling behaviour over the parameter and fitting ranges investigated. This intermittency 
	is understood to arise from the singular contribution to the vorticity near $+1/2$
	defects only, which also results in large vorticity-gradient magnitudes 
	near $+1/2$ defect cores. As a result, $+1/2$ defect cores become the natural 
	sources of extreme events. Furthermore, the tail of the vorticity-gradient 
	magnitude distribution exhibits a power law, which is consistently verified 
	through DNS results.
	
	In a recent work (Ref.~\cite{Pal2026}), it was also shown that active nematic flows are
	intermittent; however, in the Stokes limit, intermittency appeared only in the 
	second differences of the velocity increments. Those results were obtained for 
	$\mathscr{N}>1$, i.e., when the active length scale $\ell_\alpha$ was smaller than 
	the characteristic defect core radius. As a result, the flow is qualitatively 
	different from the case when $\mathscr{N}\ll1$. It was also shown that extreme
	events were generated locally near the $+1/2$ defects, and we recover the same 
	result in the $\mathscr{N}\ll1$ regime. Overall, we complete the picture of 
	active nematics in the Stokes limit as far as intermittency is concerned. We 
	identify that $\mathscr{N}$ governs whether intermittency appears in the 
	first differences of the velocity increments and provide analytical estimates 
	of the exponents, subject to certain approximations, when $\mathscr{N}\ll1$. 
	A future direction may be to extend this construction to the 
	$\mathscr{N}\gg1$ case and obtain the exponents analytically.
	It would also be interesting to extend the analysis to a non-zero 
	flow-alignment case ($\xi\neq 0$), with inertia and substrate friction.
	
	\begin{acknowledgements}
		I would like to thank Anikat Kankaria, Siddhartha Mukherjee, 
		Aikya Banerjee and Arindam Kundagrami for comments and/or discussions.
		I am grateful to Wissenschaftliches Begegnungszentrum, G\"ottingen for their
		hospitality during my stay at G\"ottingen.
	\end{acknowledgements}
	
	\vspace{0.5cm}
	
	\textit{Note added}--While writing this manuscript, the author
	became aware of a related ongoing work on intermittency in active 
	nematic turbulence, conducted independently and in parallel by 
	M. Hillebrand, L. Puggioni, M. Vergés-Vilarrubia, O. Bantysh, 
	F. Sagués, J. Ignés-Mullol, L. Giomi, and R. Alert, which is 
	currently under preparation for publication.
	
	\bibliography{reference}

	\clearpage
	\onecolumngrid
	\setcounter{section}{0}
	\setcounter{equation}{0}
	\setcounter{figure}{0}
	\setcounter{table}{0}
	\renewcommand{\thesection}{S\arabic{section}}
	\renewcommand{\thesubsection}{S\arabic{section}.\arabic{subsection}}
	\renewcommand{\theequation}{S\arabic{equation}}
	\renewcommand{\thefigure}{S\arabic{figure}}
	\renewcommand{\thetable}{S\arabic{table}}
	\renewcommand{\theHsection}{S\arabic{section}}
	\renewcommand{\theHequation}{S\arabic{equation}}
	\renewcommand{\theHfigure}{S\arabic{figure}}
	\renewcommand{\theHtable}{S\arabic{table}}
	
	\begin{center}
		{\large\bfseries Supplemental Material for\\
			``A theory of intermittency in active nematics at a low density of defects''}\\[6pt]
		Bikram Pal
	\end{center}

	\section{Details of DNS}
	Direct numerical simulations (DNSs) of 2D incompressible 
	active nematohydrodynamics were performed using a pseudospectral 
	method. All simulations were carried out in a 2D periodic 
	domain with $N^2=4096^2$ collocation points. We retained only the 
	Fourier modes with wavenumbers up to $N/6$ in each direction to avoid
	any aliasing errors . The 
	equations of motion are given in the main text. We used 
	$L=12\pi,24\pi$, $A=-0.3$, $C=0.3$, $\Gamma=0.34$, $K=0.005$, 
	$\xi=0$, and $\eta=0.1$. The activity parameter $\alpha$ is specified 
	in the corresponding figure legends. The equations were integrated 
	in time using a fourth-order Runge--Kutta (RK4) scheme, with time 
	steps in the range $0.0001\leq\Delta t\leq0.002$. Each simulation 
	was evolved for a sufficiently long time to reach a non-equilibrium 
	statistically stationary state.
	\section{Movie caption}
	The the caption of the movie available here~\cite{video} is given below.
	
	\vspace{0.25cm}
	\noindent
	\textbf{Flow dynamics of active nematics at zero Reynolds number 
	(Stokes limit) with low defect density}. (Left) Evolution of the scalar nematic 
	order parameter $S$, normalized by its root-mean-square value $S_{\mathrm{rms}}$. 
	Colors are in grey scale, i.e., White denotes $S/S_{\mathrm{rms}} \sim 1$ 
	and black denotes $S/S_{\mathrm{rms}}\sim 0$. 
	Directors are shown as black rods. Red circles mark $+1/2$ defects and blue 
	triangles mark $-1/2$ defects. (Right) Evolution of the vorticity field $\omega$. 
	Lagrangian tracer trajectories are overlaid on both panels and $t_0$ marks the time
	when stationary state was reached.
	
\end{document}